\documentclass[runningheads]{llncs}
\usepackage[T1]{fontenc}
\usepackage{graphicx}
\usepackage[printonlyused]{acronym}
\usepackage{float}
\usepackage[inline]{enumitem}
\usepackage{booktabs}
\usepackage{xcolor}
\usepackage{url}
\urldef{\doiurl}\url{http://dx.doi.org/10.1007/978-3-032-27993-4_37}

\usepackage{acronym}

\acrodef{3GPP}{3rd Generation Partnership Project}
\acrodef{5GC}{5G Core Network}
\acrodef{AAG}{Analytical Attack Graph}
\acrodef{ABAC}{Attributed-Based Access Control}
\acrodef{ACTI}{Actionable \acl{CTI}}
\acrodef{ACL}{Access Control List}
\acrodef{ATI}{Actionable Threat Intelligence}
\acrodef{AE}{Analytics Engine}
\acrodef{AI}{Artificial Intelligence}
\acrodef{AMI}{Advanced Metering Infrastructure}
\acrodef{API}{Application Programming Interface}
\acrodef{APT}{Advanced Persistent Threat}
\acrodef{AR}{Autonomous response}
\acrodef{AS}{Authorization Server}
\acrodef{AWS}{Amazon Web Services}
\acrodef{BEAM}{Bogdan's Erlang Abstract Machine}
\acrodef{BPF}{Berkeley Packet Filter}
\acrodef{BSD}{Berkeley Software Distribution}
\acrodef{C2}{Command and Control}
\acrodef{CASB}{Cloud Access Security Broker}
\acrodef{CBOR}{Concise Binary Object Representation}
\acrodef{CC}{Context Collector}
\acrodef{CDT}{Cyber-security Digital Twin}
\acrodef{CFA}{Control-Flow Attestation}
\acrodef{CI/CD}{Continuous Integration/Continuous Delivery}
\acrodef{CLI}{Command Line Interface}
\acrodef{CM}{Context Manager}
\acrodef{CMS}{Cloud Management Software}
\acrodef{CN}{Core Network}
\acrodef{CNAPP}{Cloud-Native Application Protection Platform}
\acrodef{CP}{Context Provider}
\acrodef{CPS}{Cyber–Physical System}
\acrodef{CSF}{Cyber-Security Function}
\acrodef{CSIRT}{Computer Security Incident Response Team}
\acrodef{CSPM}{Cloud Security Posture Management}
\acrodef{CSP}{Cloud Service Provider}
\acrodef{CTI}{Cyber-Threat Intelligence}
\acrodef{CWPP}{Cloud Workload Protection Platform}
\acrodef{DAA}{Direct Anonymous Attestation}
\acrodef{DAST}{Dynamic Application Security Testing}
\acrodef{DDoS}{Distributed \ac{DoS}}
\acrodef{DHCP}{Dynamic Host Configuration Protocol}
\acrodef{DHP}{Data Handling Pipeline}
\acrodef{DID}{Decentralized IDentifiers}
\acrodef{DLNA}{Digital Living Network Alliance}
\acrodef{DNS}{Domain Name System}
\acrodef{DoS}{Denial of Service}
\acrodef{DPI}{Deep Packet Inspection}
\acrodef{DRL}{Deep Reinforced Learning}
\acrodef{DS}{Data Streaming}
\acrodef{DSC}{Digital Service Chain}
\acrodef{DSP}{Digital Service Provider}
\acrodef{DSO}{Distribution System Operator}
\acrodef{DT}{Digital Twin}
\acrodef{E2E}{End-to-End}
\acrodef{eMBB}{enhanced Mobile BroadBand}
\acrodef{eBPF}{extended Berkeley Packet Filter}
\acrodef{ECA}{Event-Condition-Action}
\acrodef{EM}{Enrichment Module}
\acrodef{EUI}{Extended Unique Identifier}
\acrodef{FaaS}{Function-as-a-Service}
\acrodef{FL}{Federated Learning}
\acrodef{FSC}{Federated Service Chaining}
\acrodef{FTP}{File Transfer Protocol}
\acrodef{FWaaS}{Firewall-as-a-Service}
\acrodef{GSM}{Global System for Mobile Communications}
\acrodef{GSMA}{GSM Association}
\acrodef{GUARD}{A cybersecurity framework to GUArantee Reliability and trust for Digital service chains}
\acrodef{GUI}{Graphical User Interface}
\acrodef{HCEG}{Hybrid Cyber-Energy Graph}
\acrodef{HDIT}{Hybrid Digital Inter-Twin}
\acrodef{HTTP}{Hyper-Text Transfer Protocol}
\acrodef{HTTPS}{Hyper-Text Transfer Protocol over SSL}
\acrodef{I2NSF}{Interface to Network Security Functions}
\acrodef{IaaS}{Infrastructure-as-a-Service}
\acrodef{IaC}{Infrastructure-as-Code}
\acrodef{IACD}{Integrated Adaptive Cyber Defense}
\acrodef{IAM}{Identity and Access Management}
\acrodef{IANA}{Internet Assigned Numbers Authority}
\acrodef{ICT}{Information and Communication Technology}
\acrodef{IdM}{Identity Management}
\acrodef{IDS}{Intrusion Detection System}
\acrodef{IDSA}{ International Data Spaces Architecture}
\acrodef{IED}{Intelligent Electronic Device}
\acrodef{IETF}{Internet Engineering Task Force}
\acrodef{IoC}{Indicator of Compromise}
\acrodefplural{IoC}[IoCs]{Indicators of Compromise}
\acrodef{IOS}{Internetwork Operating System}
\acrodef{IoT}{Internet of Things}
\acrodef{IP}{Internet Protocol}
\acrodef{IPS}{Intrusion Prevention System}
\acrodef{IPv4}{Internet Protocol version 4}
\acrodef{IPv6}{Internet Protocol version 6}
\acrodef{IR}{Incident Response}
\acrodef{ISP}{Internet Service Provider}
\acrodef{IT}{Information Technology}
\acrodef{JADN}{JSON Abstract Data Notation}
\acrodef{JSON}{JavaScript Object Notation}
\acrodef{JWT}{JSON Web Token}
\acrodef{LLDP}{Link Layer Discovery Protocol}
\acrodef{LoRa}{Long Range}
\acrodef{LoRaWAN}{Long Range Wide Area Network}
\acrodef{LSTM}{Long Short Term Memory}
\acrodef{M2M}{Machine-to-Machine}
\acrodef{MAC}{Medium Access Control}
\acrodef{MANO}{Management and Orchestration}
\acrodef{MEC}{Multi-access Edge Computing}
\acrodef{MDR}{Managed Detection and Response}
\acrodef{MIoT}{Massive \ac{IoT}}
\acrodef{MIRANDA}{improved automation in Monitoring, detectIon and Response to cyber-attacks by ActioNable cyber-threat intelligence for Digital systems and infrAstructures}
\acrodef{MISP}{Malware Information Sharing Project} 
\acrodef{MitM}{Man-in-the-Middle}
\acrodef{ML}{Machine Learning}
\acrodef{mMTC}{massive Machine Type Communication}
\acrodef{MQTT}{Message Queuing Telemetry Transport}
\acrodef{MTD}{Malicious Traffic Description} 
\acrodef{MSOC}{Managed SOC}
\acrodef{MUD}{Manufacturer Usage Description}
\acrodef{MSS}{Managed Security Services}
\acrodef{NACL}{Network Access Control List}
\acrodef{NF}{Network Function}
\acrodef{NFV}{Network Function Virtualization}
\acrodef{OASIS}{Organization for the Advancement of Structured Information Standards}
\acrodef{OAuth2}{Open Authorization 2.0}
\acrodef{OODA}{Observe, Orient, Decide, Act}
\acrodef{OpenC2}{Open Command and Control}
\acrodef{OpenDXL}{Open Data eXchange Layer}
\acrodef{OS}{Operating System}
\acrodef{OS-INT}{Open Source Intelligence}
\acrodef{OT}{Operational Technology}
\acrodef{PaaS}{Platform-as-a-Service}
\acrodef{PLC}{Power Line Communication}
\acrodef{PMU}{Phasor Measurement Unit}
\acrodef{PN}{Petri Network}
\acrodef{QoS}{Quality of Service}
\acrodef{RAN}{Radio Access Network}
\acrodef{RAST}{Run-time Application Security Testing}
\acrodef{RBAC}{Role-Based Access Control}
\acrodef{REST}{Representational State Transfer}
\acrodef{RFC}{Request for Comments}
\acrodefplural{RFC}[RFCs]{Requests for Comments}
\acrodef{RO}{Resource Owner}
\acrodef{RoT}{Root-of-Trust}
\acrodefplural{RoT}[RoTs]{Roots-of-Trust}
\acrodef{RS}{Resource Server}
\acrodef{RTU}{Remote Terminal Unit}
\acrodef{RTT}{Round Trip Time}
\acrodef{SaaS}{Software-as-a-Service}
\acrodef{SAFE}{SIM Applet For Secure End-2-End}
\acrodef{SASE}{Secure Access Service Edge}
\acrodef{SAST}{Static Application Security Testing}
\acrodef{SBoM}{Software Bill of Materials}
\acrodef{SC}{Security Controller}
\acrodef{SCADA}{Supervisory Control And Data Acquisition}
\acrodef{SCG}{Service Context Graph}
\acrodef{SG}{Service Graph}
\acrodef{SDM}{Smart Data Model}
\acrodef{SF}{Service Function}
\acrodef{SFC}{Service Function Chaining}
\acrodef{SIEM}{Security Information and Event Management}
\acrodef{SIM}{Subscriber Identity Module}
\acrodef{SLP}{Service Location Protocol}
\acrodef{SLPF}{StateLess Packet Filter}
\acrodef{SOA}{Service-Oriented Architecture}
\acrodef{SOAR}{Security Orchestration and Automated Response}
\acrodef{SOC}{Security Operation Center}
\acrodef{SOCaaS}{\ac{SOC}-as-a-Service}
\acrodef{SPDX}{System Package Data Exchange}
\acrodef{SPF}{Stateless Packet Filtering}
\acrodef{SQL}{Structured Query Language}
\acrodef{SDN}{Software-Defined Networking}
\acrodef{SSDP}{Simple Service Discovery Protocol}
\acrodef{SSO}{Single Sign-On}
\acrodef{STIX}{Structured Threat Information eXpression}
\acrodef{STIX2}{Structured Threat Information eXpression v2}
\acrodef{TAXII}{Trusted Automated Exchange of Intelligence Information}
\acrodef{TCP}{Transmission Control Protocol}
\acrodef{TEE}{Trusted Execution Environment}
\acrodef{TI}{Threat Intelligence}
\acrodef{TIM}{Threat Intelligence Management}
\acrodef{TL}{Transfer Learning}
\acrodef{TLS}{Transport Layer Security}
\acrodef{TPM}{Trusted Platform Module}
\acrodef{TS}{Time Series}
\acrodef{TSO}{Transmission System Operator}
\acrodefplural{TTP}[TTPs]{Tactics, Techniques, and Procedures}
\acrodef{TTP}{Tactic, Technique, and Procedure}
\acrodef{TS}{Time Series}
\acrodef{UDP}{User Datagram Protocol}
\acrodef{UE}{User Equipment}
\acrodef{UPnP}{Universal Plug and Play}
\acrodef{URI}{Uniform Resource Identifier}
\acrodef{URL}{Uniform Resource Locator}
\acrodef{VC}{Verifiable Credential}
\acrodef{VM}{Virtual Machine}
\acrodef{VNF}{Virtual Network Function}
\acrodef{VoIP}{Voice-over-IP}
\acrodef{UA}{User Agent}
\acrodef{UML}{Unified Modeling Language}
\acrodef{XaaS}{Everything-as-a-Service}
\acrodef{XAI}{eXplainable \acl{AI}}
\acrodef{XDR}{eXtended Detection and Response}
\acrodef{XML}{eXtensible Markup Language}
\acrodef{XSS}{Cross-Site Scripting}
\acrodef{YAML}{YAML Ain't Markup Language}
\acrodef{WAF}{Web Application Firewall}
\acrodef{WS-DD}{Web Services Dynamic Discovery}
\acrodef{ZT}{Zero Trust}

\newcommand{\new}[1]{#1}

\begin{document}
\title{Homogeneous Control of Security Functions via Cross-Domain Delegation%
\thanks{Accepted manuscript of the paper published in \emph{ICT Systems Security and Privacy Protection (IFIP SEC 2026)}, IFIP Advances in Information and Communication Technology, vol.~787, Springer. The final publication is available at Springer via \doiurl.}}
%
%
\author{Nicola Poidomani\inst{1} \and
Daniele Canavese\inst{2}\orcidID{0000-0002-4265-7743} \and
Daniele Bringhenti\inst{1}\orcidID{0000-0002-3086-7364} \and
Fulvio Valenza\inst{1}\orcidID{0000-0002-8471-3029} \and
Matteo Repetto\inst{2}\orcidID{0000-0001-8478-2633}
}
\authorrunning{N. Poidomani et al.}
\institute{Politecnico di Torino, Turin, Italy\\
\email{nicola.poidomani@studenti.polito.it\\\{daniele.bringhenti,fulvio.valenza\}@polito.it}
\and
CNR-IMATI, Genoa, Italy\\
\email{\{daniele.canavese,matteo.repetto\}@cnr.it}}
\maketitle              
\begin{abstract}

Open Command and Control (\acs{OpenC2}) was designed to facilitate the orchestration of heterogeneous cyber-defense technologies through a vendor-agnostic language. However, while the standard integrates secure transfer protocols, it lacks a common prescriptive mechanism for \ac{IAM}. This  choice leaves a significant architectural gap, jeopardizing the applicability of Managed Security Service (\acs{MSS}), where cross-domain delegation is a critical issue. 
This paper addresses this gap by proposing a robust \ac{IAM} framework based on the \acs{OAuth2} mechanism. Our work addresses the `impedance mismatch' between the browser-centric approach of \acs{OAuth2} and automated, non-interactive \acs{OpenC2} controllers. To this end, we introduce a novel Headless User Agent component that manages user credentials without requiring human interaction via a browser or other tools. Additionally, we integrate fine-grained access control for the execution of \acs{OpenC2} commands, which implements the basic security principle of least privileges. 
The overall solution is implemented as a modular extension of the \texttt{otupy} OpenC2 library, and supports both \acs{HTTP} and \acs{MQTT} transfer bindings. Experimental validation demonstrates the functional correctness of the identity management and access control layers. At the same time, performance analysis quantifies the overhead introduced by per-request token introspection at approximately 14.5 ms, confirming the approach's viability for real-time operational environments.


\end{abstract}
\section{Introduction}
\label{sec:introduction}
The relentless evolution of digital applications and infrastructures into complex, heterogeneous, and multi-ownership service chains has created a fertile ground for cyberattacks. High-frequency, automated, and \ac{AI}-driven attacks have obsoleted static and perimeter-based defense models, and made traditional, reactive, and human-led defense mechanisms insufficient \cite{matteo:24:05}.

To maintain operational resilience, organizations are increasingly shifting towards complex \ac{SOAR} solutions that require coordinating heterogeneous security technologies, such as firewalls, \acp{IDS}, and endpoint protection platforms, into a cohesive defense fabric \cite{lawson:23}. Additionally, the growing complexity of attacks and the ever-evolving threat landscape require skills and operational capacity that small businesses cannot afford, hence pushing them to externalize security services \cite{norton:24}. In these scenarios, the current heterogeneity of security tools and lack of interoperability between different vendors result in largely fragmented environments, which hinder orchestration and delay response times \cite{gaehtgens:21}. Indeed, the  traditional reliance on proprietary \acp{API} or inflexible adaptation layers, such as \acp{CASB}, has proven insufficient for scalable automation, creating a strong demand for open, standardized interfaces to discover and uniformly control cyber-defense functions.

To address this interoperability challenge, the \ac{OASIS} consortium has proposed \ac{OpenC2}, a vendor-agnostic language designed to command and control cyber-defense functions at machine speed. By abstracting specific actions (e.g., block an IP address, quarantine a file) from the underlying implementation, \ac{OpenC2} promises to unify the operational layer of cyber defense across diverse infrastructures. The specification defines in detail the overall language, extension mechanisms, and serialization requirements, and builds on the existing security layers of common transfer protocols, namely \ac{HTTP} and \ac{MQTT}. While this approach is perfectly acceptable for encryption and integrity of point-to-point message exchanges, it breaks the expected homogeneity across domains for authentication and authorization, which becomes a major issue in the context of \ac{MSS}. As a matter of fact, in these scenarios organizations still deploy security appliances, but  delegate monitoring, analysis, detection, and response operations to external \acp{SOC} operated by third-party operators. The latter require therefore access to security tools to run commands in the customer's infrastructure (e.g., to change firewall rules, to isolate a compromised host), but this should happen without giving them unrestricted administrative access or sharing long-term credentials. An additional challenge is given by the participation in collaborative security operations encompassing entire service chains, where a long-lived mutual trust relationship is unlikely to be established between service owners and one or more security providers \cite{matteo:24:05}.

Despite of the broad range available for the \ac{HTTP} protocol\footnote{\url{https://www.iana.org/assignments/http-authschemes/http-authschemes.xhtml}.}, \ac{MQTT} only implements a few authentication mechanisms, namely username/password, X.509 certificates, and \ac{JWT}. The only common option is limited to the transport of \ac{OAuth2} tokens, which is quite common today, but without defining the backing \ac{IAM} framework, especially for access control. Moreover, three of the four authorization-granting flows defined by \ac{OAuth2} require human interaction, whereas the last one (Client Credential Flow) requires strong trust between the service owner and the security provider (often the same entity). \new{In the managed security service deployments we target, the service owner often requires the enforcement actions to be attributable to a specific operator identity or role (enabling separation of duties), a feature that Client Credentials do not natively support. Our goal is therefore not to replace Client Credentials universally, but to enable deployments where user-bound authorization is required while OpenC2 controllers remain non-interactive.}

Our work improves the \ac{OpenC2} design, coupling it with a comprehensive \ac{IAM} framework based on \ac{OAuth2}. We propose an architecture where \ac{OpenC2} Producers operate as \ac{OAuth2} Clients, obtaining time-limited, revocable access tokens to interact with Consumers. The main contributions of our work are:
\begin{enumerate*}
    \item a non-interactive \emph{Authorization Code} flow where a Headless User Agent  replaces the browser and removes the user-centric delegation;
    \item fine-grained access control on the execution of \ac{OpenC2} commands, able to distinguish between monitoring and enforcement operations on different digital resources;
    \item extension of an open-source \ac{OpenC2} library to support multiple token-based \ac{IAM} frameworks with a concrete implementation for \ac{OAuth2} --- the source code which is freely available online\footnote{\url{https://github.com/mattereppe/otupy}}.
\end{enumerate*}

The rest of the paper is organized as follows. Sec. \ref{sec:related_work}  reviews the current state-of-the-art about homogeneous interfaces to security functions and \ac{IAM} frameworks. Sec. \ref{sec:openc2-primer} gives an overview of the \ac{OpenC2} language and framework. Sec. \ref{sec:oauth2flow} illustrates the modified Authorization Code flow for non-interactive \ac{OpenC2} sessions, whose implementation is described in Sec. \ref{sec:implementation} and validated in Sec. \ref{sec:validation}. Finally, we give our conclusion and future work in Sec. \ref{sec:conclusion}.

\section{Related Work}
\label{sec:related_work}


\ac{OpenC2} \cite{mavroeidis:20}, standardized by \ac{OASIS} \cite{openc2:19,openc2-arch:22}, adopts an imperative command-response paradigm optimized for machine-to-machine communications. It defines a vendor-agnostic language to instruct cyber-defense technologies (the \textit{Actuators}) to perform specific actions (e.g., \texttt{deny}, \texttt{query}) on specific targets (e.g., \texttt{ipv4\_connection}, \texttt{file}). 

To ensure secure access and delegation in such distributed architectures, several established identity management protocols are available, though typically decoupled from command standards:
\begin{itemize}
    \item SAML \cite{saml:05} is an XML-based standard for exchanging authentication and authorization data between an Identity Provider and a Service Provider. While historically dominant in enterprise \ac{SSO}, its verbose XML payloads make it less suitable for constrained \ac{M2M} environments.
    \item OAuth2 \cite{rfc6749} is the industry standard for authorization, enabling third-party applications to obtain limited access to an \ac{HTTP} service via access tokens. Its \ac{JSON}-friendly format and clear separation of roles make it the de facto choice for modern API protection.
    \item OIDC \cite{oidc:14} acts as a simple identity layer built on top of the OAuth2 protocol. It allows clients to verify the identity of the end-user based on the authentication performed by an Authorization Server, effectively bridging the gap between authorization and authentication.
\end{itemize}

Despite the availability of such protocols, early general-purpose \ac{OpenC2} implementations were limited to basic message serialization and lacked support for transport-layer protocols. More comprehensive implementations emerged only in subsequent years, typically incorporating \ac{HTTP} as the primary transport mechanism (e.g., \textit{OIC} \cite{oif-orchestrator:22,oif-device:24}, \textit{Yuuki} \cite{yuuki:22}) and, less frequently, \ac{MQTT} (e.g., \textit{Otupy} \cite{matteo:25:11}). However, none of these solutions provided native support for \ac{IAM} integration. To the best of our knowledge, this work represents the first \ac{OpenC2} extension to fully integrate an \ac{IAM} framework based on OAuth2.

\section{\acs{OpenC2} Primer}
\label{sec:openc2-primer}
\ac{OpenC2}, developed by \ac{OASIS}, provides a vendor-agnostic, machine-readable language to orchestrate cyber defense operations at machine speed. Its primary goal is to enable interoperability among heterogeneous security technologies, such as firewalls or \acp{IDS}, by decoupling the command logic from the underlying implementation details.

The framework relies on a request-response architecture defined by two primary roles \cite{openc2-arch:22}: the Producer and the Consumer. The \emph{Producer} is the orchestration entity responsible for decision-making and issuing commands. The \emph{Consumer} is the managed entity that receives, parses, and executes the commands. The specific execution logic is handled by internal components known as \emph{Actuators}, which translate the abstract instructions into device-specific actions.

The operational workflow begins with the Producer generating a \textit{Command}. The syntax is structured around a semantic tuple \cite{openc2:19}: an \emph{Actuator} (the subject which will run the command, e.g., a specific firewall instance), an \emph{Action} (a verb specifying the operation to perform, e.g., \texttt{deny}, \texttt{query}), a \emph{Target} (the object of the action, e.g., \texttt{ipv4\_connection}), and some optional \emph{Arguments} (complements that specify how or when the action is performed, e.g., \texttt{start\_time}). To ensure consistency across different devices, \ac{OpenC2} utilizes \textit{Actuator Profiles}, which define the valid subset of actions and targets for specific security functions (e.g., \ac{SPF} \cite{openc2-slpf:19}).

Commands are serialized (typically in \ac{JSON} format) and transmitted over agnostic transfer protocols such as \ac{HTTPS} \cite{openc2-https:19} or \ac{MQTT} \cite{openc2-mqtt:21}. Upon receipt, the Consumer routes the message to the appropriate actuator for execution and returns a \textit{Response} containing a status code (e.g., 200 OK).

\section{\acs{OAuth2} Integration in \acs{OpenC2}}
\label{sec:oauth2flow}
The \ac{OAuth2} \cite{rfc6749} framework enables users to access their own data and resources within a third-party application without sharing their credentials. The third party obtains limited access to digital resources on behalf of its owner. \ac{OAuth2} identifies the following roles:

\begin{itemize}
    \item \emph{\ac{RO}}: the owner of a protected resource who has the right to grant access (usually a person using a web browser);
    \item \emph{\ac{RS}}: the entity hosting the protected resource and enforcing access control (usually a web server or file storage service);
    \item \emph{Client}: an application accessing a protected resource on behalf of \acp{RO} (e.g., a web application that accesses a user's files);
    \item \emph{\ac{AS}}: an application that issues cryptographic tokens for accessing a protected resource after successful authentication of its owner.
\end{itemize}

In the \ac{OAuth2} workflow, when the \ac{RO} uses a Client of a third party, the latter asks a grant to the former to access one private resources of his/hers. Such a grant is then used to retrieve a token from the \ac{AS}, which is then provided to the Resource Server to obtain the resource. After validating the token, the Resource Server will give access to the protected resource. There are four mechanisms for granting access to a Client: three require human intervention, and the last one implies that protected resources are owned by the client. The \textit{authorization code} is the far most common user-initiated and browser-driven mechanism used by web applications that need access to a user's personal data. In this case, the Client (web application) redirects the browser of the user (\ac{RO}) to the login page of the Authentication Server, where the user  provides their credentials and an authorization code is released to the Client. 

The entire \ac{OAuth2} workflow is designed for use with \ac{HTTP}, since many operations rely on \ac{HTTP} redirections. However, \ac{OAuth2} tokens use standard formats (e.g., \ac{JWT}), which are used by many other protocols (including \ac{MQTT}).

\subsection{Security Delegation with \ac{OpenC2}}

Beyond plain authentication, the most challenging aspect of an \ac{IAM} for \ac{OpenC2} is the possibility to support delegation models, including \ac{MSS}. Here, the main purpose is to allow system administrators to grant security operators selective access to  digital infrastructures and services for security monitoring and enforcement under access- and role-based access control policies, without the overhead of managing static trust relationships and credentials. This allows far more flexible, dynamic, and scalable authorization frameworks, once the attributes and roles of external entities are guaranteed by trusted identity providers. Typical application scenarios range from the management of different teams within the same organization (e.g., developers, devops, security staff) to externalization to one or more security service providers, including new forms of collaborative detection and response strategies across service and software supply chains \cite{matteo:24:05}.

Once the dichotomy between service owners and security operators is clear, \ac{OpenC2} entities can be mapped to \ac{OAuth2} roles in a quite straightforward way:
\begin{itemize}
    \item Developers, system administration, service providers are \acp{RO} that deploy security functions (protected resources) in their own infrastructures and services;
    \item A Producer is a Client operated by a security provider that needs to access security functions;
    \item A Consumer is the Resource Server of the service/infrastructure owner that controls security functions;
    \item A \emph{\ac{UA}} replaces the user's browser, which is used for web applications.
\end{itemize}

\begin{figure}[H]
    \centering
    \includegraphics[width=1\textwidth]{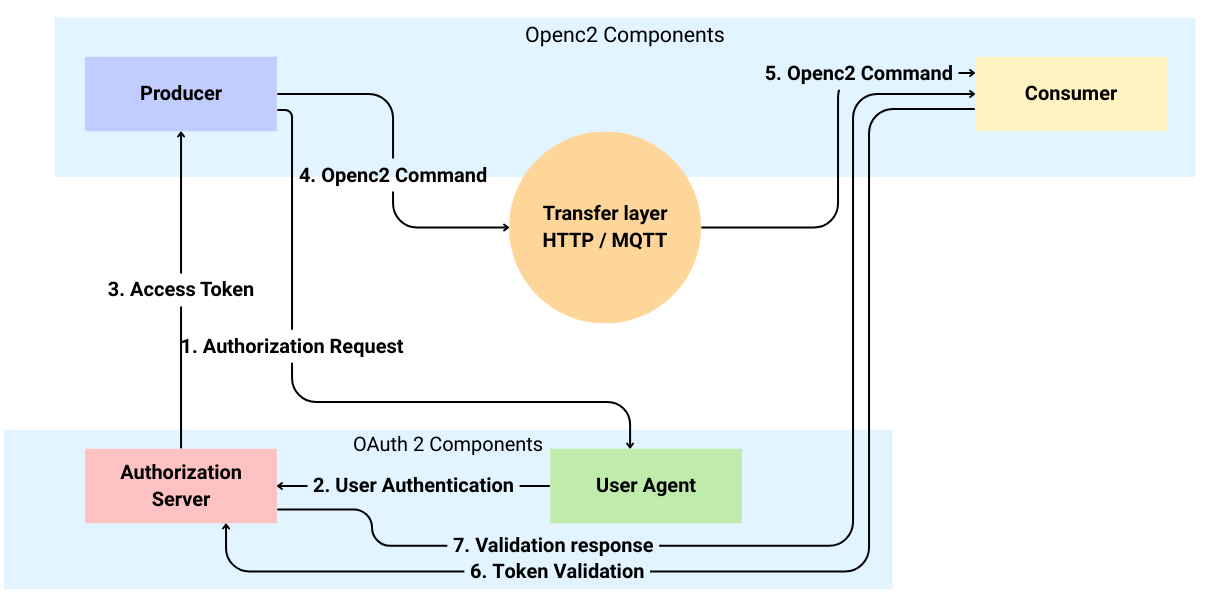}
    \caption{High-level workflow of the OAuth 2.0 integration in OpenC2.}
    \label{fig:architecture}
\end{figure}

The high-level integration of the \ac{OAuth2} flow into \ac{OpenC2} operation is illustrated in Fig.~\ref{fig:architecture}. 
This simplified workflow establishes a clear separation of duties by decoupling identity the life-cycle management from the command execution logic. 
Among the four grant types available for \ac{OAuth2}, the authorization code best fits the target scenario we address (besides being the recommended option), because it leaves the \ac{RO} the control to grant or deny the security operator.
However, this flow is designed to be user-initiated and browser-driven, which turns into a critical ``impedance mismatch'' with the intended usage of \ac{OpenC2} agents, which are typically automated scripts, background daemons, or \ac{CLI} tools lacking a graphical interface. 

\vspace{-0.5cm}
\vspace{-0.5cm}

To address the above issue, we designed a headless Authorization Code flow that maintains compatibility with existing implementations (especially Authentication Servers). It includes a User Agent that automates the login process and verification of third-party attributes.

Specifically, the workflow proceeds as follows. First, the Producer submits an authorization request to the \ac{UA} (step~1). The \ac{UA} then contacts the \ac{AS} to validate the request (step~2) and subsequently returns an access token to the Producer (step~3). Once the authorization phase is completed, the OpenC2 operational workflow can begin. Using a supported transfer protocol (typically HTTP or MQTT), the Producer sends a command to the Consumer, embedding the obtained access token (steps 4 and 5). Upon receipt, the Consumer contacts the \ac{AS} to validate the access token (step~6), which, in turn, provides the corresponding validation response to the Consumer (step~7). If the authentication and authorization checks are successful, the Consumer proceeds with the execution of the requested command.

\subsection{Headless Authorization Code Workflow}

Fig.~\ref{fig:sequence} shows the Provider-initiated \ac{OAuth2} authorization sequence for \ac{OpenC2}, giving a more detailed view of the workflow with respect to Fig.~\ref{fig:architecture}. The main steps are as follows:

\vspace{-2em}
\begin{figure}[H]
    \centering
    \includegraphics[width=\textwidth]{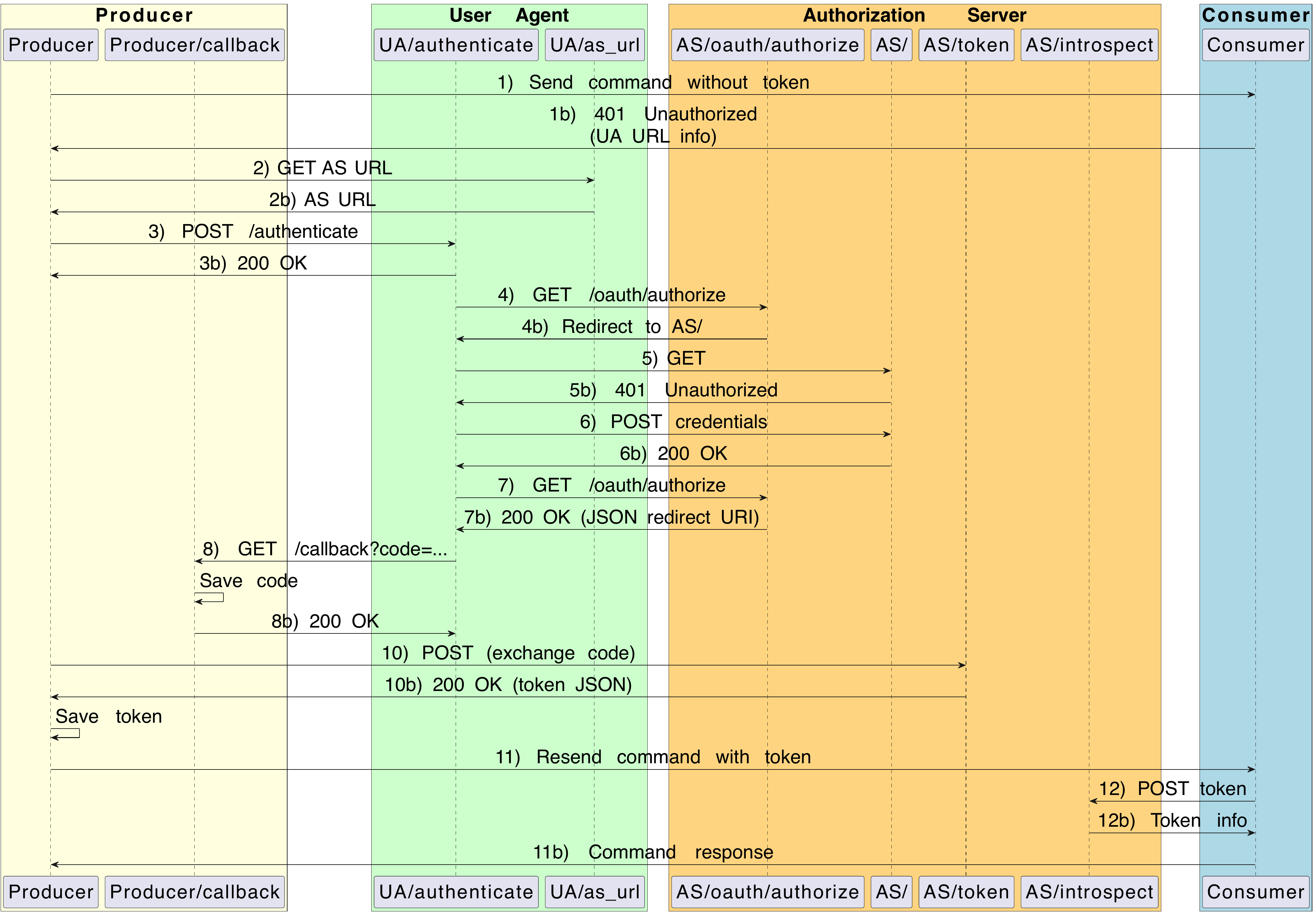}
    \caption{Sequence diagram of the complete authentication and command execution flow.}
    \label{fig:sequence}
\end{figure}
\vspace{-2em}

\begin{enumerate}[label=\alph*.]
    \item \emph{Discovery and Trigger} (steps 1 and 1b): The flow is triggered automatically when a Producer sends a command without a valid token (``lazy initiation''). If the Consumer rejects the request (e.g., via \ac{HTTP} 401 Unauthorized), the response includes the endpoint (URL) of the User Agent.
    
    \item \emph{Authorization Grant} (from step 2 to step 7b): If authorization is requested in the response, the Producer extracts the UA endpoint and initiates an \ac{OAuth2} session. The \ac{UA} determines whether to grant access (e.g., checking the claimed identity and perhaps a X.509 certificate), and, if needed, it retrieves an authorization grant from the \ac{AS}. The decision may come from a human operator or (preferably) be fully automated according to access policies.
     
    \item \emph{Token Issuance} (from step 8 to step 10b): Upon successful authentication, the \ac{AS} delivers a single-use authorization code to a callback endpoint previously registered by the Producer. This prevents spoofing attacks from malicious actors. The Producer then directly supplies this code  to the \ac{AS} via a secure back-channel to get an access token.
    
    \item \emph{Authenticated Execution} (from step 11 to step 11b): The Producer re-transmits the command, including the authorization token (e.g., as a Bearer Token in \ac{HTTP}). The Consumer validates it, typically via an introspection call to the \ac{AS}, and enforce local fine-grained \ac{RBAC} / \ac{ABAC} policies.
\end{enumerate}

\subsection{Fine-Grained Authorization Model}
\label{subsec:authz_model}

While the \ac{OAuth2} framework efficiently handles identity verification and delegation (authentication), it does not inherently define \textit{which} specific \ac{OpenC2} commands an authenticated Producer is allowed to execute. To address this, our proposed architecture includes a fine-grained authorization layer that acts as a Policy Enforcement Point (PEP) downstream of the identity check.

The authorization logic is designed around the \ac{RBAC} model, enhanced with attribute-based constraints. We adopt a formal decision engine based on the PERM (Policy, Effect, Request, Matchers) metamodel \cite{casbin-perm}, where every incoming \ac{OpenC2} command is mapped to a request triple consisting of:
\begin{itemize}
    \item \emph{Subject}: The identity of the Operator, extracted from the \ac{OAuth2} access token (e.g., the \textit{client\_id} or a specific role claim).
    \item \emph{Target}: The specific security capability being targeted, corresponding to the \textit{Actuator} profile (e.g., a particular firewall instance) or specific resources defined in the command target.
    \item \emph{Action}: The operation attempted by the Producer, which corresponds directly to the \ac{OpenC2} command verb (e.g., \texttt{deny}, \texttt{query}, \texttt{update}).
\end{itemize}

The model enforces a strict \emph{deny-by-default} strategy: a command is executed only if a matching policy rule explicitly allows the specific combination of subject, actuator, and action.

\section{Implementation}
\label{sec:implementation}
The proposed authentication framework has been implemented as a modular extension of \texttt{otupy},\footnote{\url{https://github.com/mattereppe/otupy/}.} a comprehensive open-source Python library designed to facilitate the development of \ac{OpenC2} entities (e.g., security controllers and actuator managers). 

\begin{figure}
    \centering
    \includegraphics[width=1\textwidth]{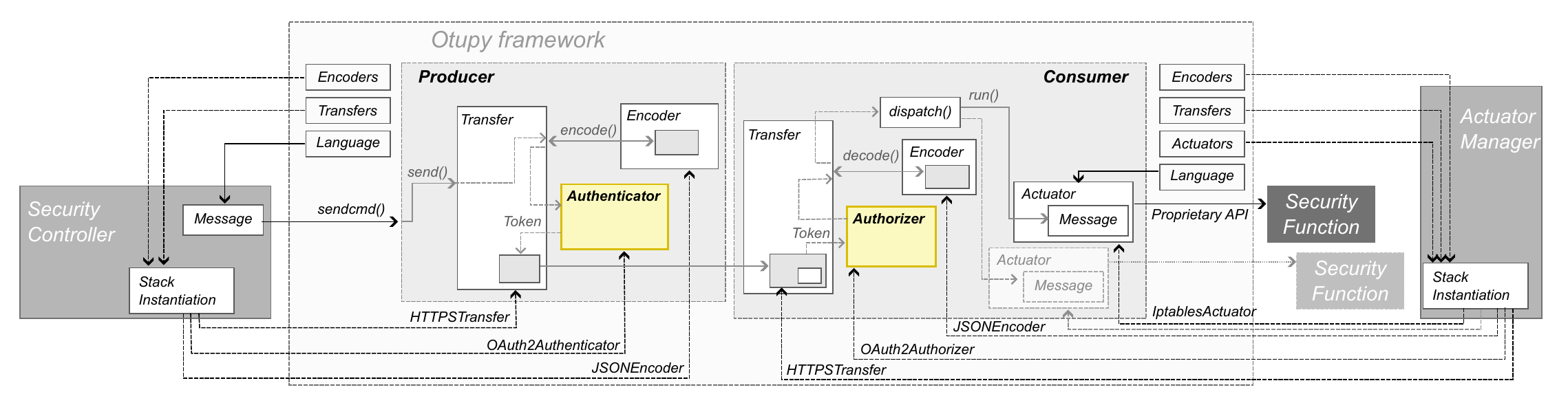} 
    \caption{Overview of the \texttt{otupy} architecture.}
    \label{fig:otupy-architecture}
\end{figure}

The library architecture is centered around two core classes, \texttt{Producer} and \texttt{Consumer}, which abstract the complexity of creating, serializing, and transmitting \ac{OpenC2} messages. \texttt{otupy} employs a flexible, pluggable, and extensible architecture where new serialization formats and transfer protocols can be incrementally added, in addition to profile definitions and actuator implementations. To this purpose, a few generic classes (\texttt{Encoder}, \texttt{Transfer}, \texttt{Actuator} provides a common interface that must be implemented by concrete components (e.g., \texttt{JSONEncoder}, \texttt{HTTPSTransfer}), which are then composed at run-time to create custom protocol stacks (see Fig.~\ref{fig:otupy-architecture}).

\vspace{-0.5cm}
\vspace{-0.5cm}

According to this approach, we provided two interface classes for token-based authentication (\texttt{Authentication}) and authorization (\texttt{Authorizer}) for the \texttt{Producer} and \texttt{Consumer}, respectively. The former is expected to retrieve a valid token using any \ac{IAM} framework; the latter is expected to validate it. Both classes have been inserted as shim layers into the message processing pipeline (see Fig.~\ref{fig:otupy-architecture}), ensuring that the core business logic remains agnostic to the underlying authorization handshake. 

While we currently only provide concrete instances for \ac{OAuth2}, respectively via the \texttt{OAuth2Authenticator} and \texttt{OAuth2Authorizer} classes, this approach allows to further extend the framework with additional \ac{IAM} frameworks without the need to modify the core library. The \ac{UA} is instead an additional component of the framework that does not require strict integration with \ac{OpenC2} components. Our implementation leverages the Flask web framework\footnote{\url{https://flask.palletsprojects.com/}} for \ac{HTTP}-based components and the \texttt{Authlib} library for \ac{OAuth2} entities. 

\subsection{\acs{OAuth2} Authentication for Producers}

A simple security controller was implemented as a \ac{CLI} application that instantiates an \ac{OpenC2} stack using \texttt{OAuth2Authenticator} for authentication, implementing the lazy initiation strategy. The \texttt{Producer} initially attempts to dispatch the command without credentials. Upon receiving a \texttt{401 Unauthorized} response (which carries the User Agent discovery URL), the authenticator triggers the grant flow. Once a valid token is obtained, the authenticator provides it to the \texttt{Transfer} binding for inclusion in the outgoing message:
\begin{itemize}
    \item \emph{\ac{HTTP} Binding}: The token is added to the standard \texttt{Authorization} header using the Bearer scheme \cite{jones:12}.
    \item \emph{\ac{MQTT} Binding}: The token is embedded into the message properties or payload, ensuring the broker and subscriber can extract it for validation \cite{mqtt:19}.
\end{itemize}

\subsection{\ac{OAuth2} Token Validation at the Consumer}

Access control at the \texttt{Consumer} is enforced by the \texttt{OAuth2Authorizer} class, which lies between the Transfer layer and the Actuator logic. This component intercepts every incoming request to perform real-time validation via \emph{Token Introspection} \cite{richer:15}, treating tokens as opaque strings to ensure immediate revocation capabilities.

The validation logic handles the protocol-specific rejection mechanisms defined by the architecture:
\begin{itemize}
    \item In \emph{\ac{HTTP}}, unauthorized requests are rejected with a \texttt{401 Unauthorized} status code.
    \item In \emph{\ac{MQTT}}, where synchronous error codes are not native to the publish-subscribe model, the Consumer publishes a specific \ac{OpenC2} response message with a \texttt{401} status to the Producer's response topic.
\end{itemize}

Crucially, in both cases the rejection payload includes the \ac{URL} of the \ac{UA}, providing the Producer with the entry point to initiate the authentication flow.

\subsection{Headless User Agent}

The \ac{UA} is the central entity that verifies the identity of security operators before granting them access to security functions.  This component is designed to solve the architectural ``impedance mismatch'' between the \ac{M2M} \ac{OpenC2} approach and the user-initiated, browser-driven \ac{OAuth2} Authorization Code flow.

Although our headless grant flow would also allow to implement the \ac{UA} as an interactive dashboard for human operators, we prefer a fully-automated approach. Our \ac{UA} is implemented as a lightweight web service that exposes two endpoints:
\begin{itemize}
    \item \texttt{/as\_url}: A discovery endpoint that allows the Producer to dynamically retrieve the base URL of the \ac{AS} for retrieving the token, hence removing the need for static configuration.
    \item \texttt{/authenticate}: The endpoint used by the Producer to request the access grant.
\end{itemize}

Internally, the complex logic is encapsulated in a dedicated \texttt{AuthAgent} class, which manages the authorization phase. This component uses the Python \texttt{requests} library to create a persistent \texttt{Session} object, which preserves cookies across HTTP redirects. 
The \texttt{AuthAgent} automates the authorization grant process: it accesses the AS authorization endpoint, programmatically handles the login form submission, and approves the consent screen if necessary. Finally, it intercepts the resulting authorization code and delivers it to the Producer's callback URL. This mechanism effectively translates the interactive \ac{OAuth2} authorization ceremony into a fully automated machine-to-machine exchange, while preserving backward compatibility with existing \ac{OAuth2} \acp{AS} (e.g., Keycloack) and identity service providers (e.g., Google, Facebook, Apple).

\new{Note also that, although we describe the \ac{UA} as a distinct component, it can be implemented as a replicated service rather than a single instance. In a production deployment, multiple \acp{UA} replicas can run behind a load balancer, thus eliminating a single point of failure scenario and increasing the system's responsiveness.}

\subsection{Policy Enforcement with Casbin}
\label{subsec:casbin_impl}

To implement the authorization model described in Section~\ref{subsec:authz_model}, the Consumer integrates \emph{Casbin}\footnote{\url{https://casbin.org/}}, a lightweight and efficient open-source access control library.
This integration follows the modular design pattern of \texttt{otupy}: the enforcement logic is injected into the message processing pipeline as a middleware, positioned immediately after the token introspection step.

We extended the \texttt{OAuth2Authorizer} component to function as the Policy Enforcement Point. The workflow proceeds as follows:
\begin{enumerate}
    \item \emph{Context Extraction}: Upon successful token validation, the middleware extracts the user's role from the token payload.
    \item \emph{Mapping}: The incoming \ac{OpenC2} message is parsed to map the Target to the policy Object and the command Action to the policy Action.
    \item \emph{Enforcement}: The middleware invokes the Casbin enforcer with the tuple $\langle role, target, action \rangle$. The enforcer then evaluates this request against a CSV-based policy file loaded at startup.
    \item \emph{Decision}: If the enforcer returns \texttt{False}, the Consumer halts the execution and returns a \texttt{403 Forbidden} response, preventing any interaction with the underlying security function.
\end{enumerate}

\section{Validation and Performance Analysis}
\label{sec:validation}
The experimental validation of the proposed framework was conducted to verify two key aspects: the functional correctness of the identity management implementation and the performance overhead introduced by the \ac{OAuth2} authentication layer.

The test environment was hosted on a single machine to eliminate network latency and jitter and improve the reproducibility of numerical results. The setup included an \ac{OpenC2} Producer, a User Agent, and a Consumer running as local processes, while  a {Keycloak\footnote{\url{https://www.keycloak.org/}} instance was deployed in a Docker container as \ac{AS}.

\subsection{Functional Validation}

The primary objective of the functional testing was to verify that the Consumer correctly enforces access control via Token Introspection, hence distinguishing between authorized and unauthorized requests.

A simple test suite was created to verify the following scenarios:

\begin{itemize}
    \item \emph{Missing Token}: Commands sent without credentials were consistently rejected by the Consumer with a \texttt{401 Unauthorized} status. 
    \item \emph{Invalid/Expired Token}: Requests carrying revoked or expired tokens were denied. In these cases, the introspection call to Keycloak returned ``\texttt{active: false},'' and the Consumer dropped the request after returning an unauthorized error.
    \item \emph{Valid Token}: Requests carrying a valid, active access token (issued by Keycloak) successfully passed the introspection check and were forwarded to the command processing logic, returning a \texttt{200 OK} status.
\end{itemize}

\subsection{Performance Analysis}
To measure the latency introduced by the whole \ac{OAuth2} \ac{IAM} framework, we compared two scenarios while sending the same set of \ac{OpenC2} commands:

\begin{itemize}
    \item \emph{Baseline}: A standard command/response exchange with no authorization.
    \item \emph{Secure}: Full framework enabled, including token generation and introspection with Keycloak.
\end{itemize}

Table~\ref{tab:producer_perf} reports the latency measured at the Producer side. We distinguish between the overall latency, which covers the entire operation lifecycle (including local serialization and deserialization of \ac{OpenC2} commands/responses), and the transfer latency, which strictly isolates the network round-trip time and the remote processing at the Consumer side.

Table~\ref{tab:consumer_perf} breaks down the internal processing time at the Consumer. As shown, the overhead is almost entirely concentrated in the authorization logic stage ($\approx$ 11.5 ms), which handles the token introspection call to the external Authorization Server.
All performance tests were conducted using the \ac{HTTP} transfer binding, and the reported values represent the average of 100 distinct iterations. We do not account for command execution because, in our simple setup, we used a dummy actuator that performed no concrete operation.

\begin{table}[H]
\caption{Producer-side performance comparison (Mean \acs{RTT}).}
\label{tab:producer_perf}
\centering
\setlength{\tabcolsep}{4pt}
\begin{tabular}{lccc}
\toprule
\textsc{metric} & \textsc{baseline [ms]} & \textsc{secure [ms]} & \textsc{overhead [ms]}\\
\midrule
overall latency  & 4.88 & 19.35 & 14.47 \\
transfer latency & 3.67 & 17.40 & 13.73 \\
\bottomrule
\end{tabular}
\end{table}
\vspace{-3.5em}

\begin{table}[H]
\caption{Consumer-side Processing Time Breakdown.}
\label{tab:consumer_perf}
\centering
\setlength{\tabcolsep}{4pt}
\begin{tabular}{lccc}
\toprule
\textsc{processing stage} & \textsc{baseline [ms]} & \textsc{secure [ms]} & \textsc{overhead [ms]} \\
\midrule
total processing & 1.01 & 13.20 & 12.19 \\
decoding & 0.43 & 0.71 & 0.28 \\
\emph{authorization logic} & \emph{0.37} & \emph{11.86} & \emph{11.49} \\
encoding & 0.21 & 0.63 & 0.42 \\
\bottomrule
\end{tabular}
\end{table}
\vspace{-1.5em}

As shown in Table~\ref{tab:producer_perf}, the secure implementation incurs approximately 14.5 ms of overhead per transaction. The breakdown in Table~\ref{tab:consumer_perf} clarifies that the majority of this latency ($\approx$ 11.5 ms) is concentrated in the authorization logic stage.
Packet-level analysis confirmed that this overhead is primarily driven by the HTTP round-trip required for the token introspection call to Keycloak. While this represents a significant relative increase compared to the baseline, it is the expected cost of performing a real-time validity check against a centralized authority, a trade-off that ensures immediate token revocation capabilities. \new{A practical optimization to decrease the overhead is to cache positive introspection responses until token expiry to avoid repeated introspection for bursty command sequences, although this approach might introduce a small delay in detecting token revocation.}


\vspace{-0.5em}

\section{Conclusion}
\label{sec:conclusion}
The lack of uniform authentication and authorization mechanisms breaks the claimed generality and portability of the \ac{OpenC2} language. This paper addressed this issue by proposing and validating a modular authentication framework based on \ac{OAuth2}, tailored explicitly for \ac{M2M} communication.

The primary contribution is the development of a headless authorization code flow, which resolves the impedance mismatch between automated tools and the \ac{OAuth2} user-initiated, browser-driven scheme. By bridging this gap, our solution implements a uniform delegation model essential for \ac{MSS} environments. It allows operators to undertake security workflows that control security functions on behalf of service and infrastructure owners using time-limited, revocable access tokens, without the need for static, overwhelming credential management.

Future enhancements to the framework will focus on optimizing performance and hardening the security posture. To mitigate the latency overhead observed during validation, possible strategies include introducing \emph{token caching} on the Consumer side and supporting self-contained \ac{JWT} tokens, enabling local validation without per-request remote introspection. Furthermore, the exchange's security could be strengthened by adopting PKCE (Proof Key for Code Exchange), providing robust protection against authorization-code interception attacks in distributed deployments.

\begin{credits}
\subsubsection{\ackname} This project has received funding from the European Union’s Horizon Europe Research and Innovation Programme under GA No. 101168144. The views and opinions expressed are those of the authors only and do not necessarily reflect those of the European Union or the European Cybersecurity Competence Centre. 

\vspace{-0.5em}

\subsubsection{\discintname}
The authors have no competing interests to declare that are relevant to the content of this article.
\end{credits}
%
%
%
\bibliographystyle{splncs04}
\bibliography{IEEEabrv, biblioSecurity, matteo, biblio}

\end{document}